\pdfoutput=1
\PassOptionsToPackage{hyphens}{url}
\documentclass[letterpaper,twocolumn,10pt]{article}
\usepackage{usenix2019_v3}
\usepackage{graphicx,booktabs,tabularx,listings,tikz,amsmath,fancyhdr}
\usepackage{placeins,float}
\usetikzlibrary{positioning,calc}

\makeatletter\renewcommand{\fnum@figure}{\figurename~\thefigure}\makeatother
\let\oldthebibliography\thebibliography
\renewcommand{\thebibliography}[1]{\oldthebibliography{#1}\setlength{\itemsep}{1pt plus 0.5pt}\setlength{\parskip}{0pt}}
\begin{document}
\date{}
\title{\Large \bf WeaveLayer: A General-Purpose Inference Framework Designed to Be Built by Coding Agents}
\author{{\rm Weiliang Liu}\\ NVIDIA\\ {\normalsize\tt weiliangl@nvidia.com}}
\maketitle
\thispagestyle{fancy}
\begin{abstract}
Traditional inference frameworks put a human reviewer on every change; existing purely agent-driven systems build a serving stack for one deployment at a time. WeaveLayer takes a path between the two: it is a \emph{general-purpose} inference framework that one engineer develops by directing coding agents. It is not limited to one type of model: it serves LLM, vision-language, speech and video models, among others. No human routinely reviews its changes line by line, yet the engineer stays deeply involved, owning direction, architecture and code taste, and reviewing the modules they care about; agents write, independently review, debug and continuously refactor the code. Its development rules go with human nature instead of against it: code expands and then contracts, and users get fewer guarantees and are asked for more. In addition, testing is optimized as the new bottleneck, and inference know-how is distilled into skills tested by blind replay. The framework design serves this method: AI acts as the compiler and code is the IR; Ops are self-contained, the runtime is model-agnostic, and a model is just a weave of layers (Ops), so most work on a model stays in its own code. On DeepSeek-V4.1-Flash under InferenceX AgentX on GB300, two months after the model's release, WeaveLayer leads the official vLLM and SGLang results at equal interactivity: by a median of 144\% and 70\% in throughput per GPU in aggregated serving, and by 15\% and 21\% in disaggregated serving. With aggregated configurations of its own, WeaveLayer further extends the highest throughput by 80\% and the highest interactivity by 21\% beyond the best aggregated vLLM or SGLang result, at matched precision under the benchmark's rules.
\end{abstract}

\section{Introduction}\label{sec:1}

LLM serving frameworks such as vLLM~\cite{vllm}, SGLang~\cite{sglang} and TensorRT-LLM~\cite{tensorrtllm} combine many components, such as schedulers, KV-cache management and speculative decoding, built by large teams over years. Coding agents have changed what such code costs to write, but not how these frameworks are built: every change still passes a human reviewer, API compatibility slows architectural change, and because these frameworks were designed around LLMs, other modalities are added as separate pipelines or sub-projects (speech, for example, in vLLM-Omni and SGLang-Omni). At the other end, existing purely agent-driven systems target one deployment at a time: VibeServe~\cite{vibeserve} synthesizes a serving stack for a given model, hardware and workload, SEIS~\cite{seis} evolves a minimal engine into a fast one for a single small model, and kernel generators~\cite{aicudaengineer,alphaevolve} optimize single operators. They do not produce a general-purpose framework, in which such components are built once and serve every model.

As models grow stronger, development can eventually become fully automated. Today, however, the division of work between humans and agents has to be weighed against what models can actually do. If too much is handed to agents, the code and architecture drift out of control: today's agents are reliable on well-bounded problems, such as a single kernel or model, but not on framework-level work that spans modules. If humans keep too much, development returns to the human-review bottleneck. We ask whether a middle point works: \emph{can engineers direct coding agents to develop a general-purpose inference framework without routine line-by-line human review, while keeping it correct and competitive with traditional frameworks across successive changes?}

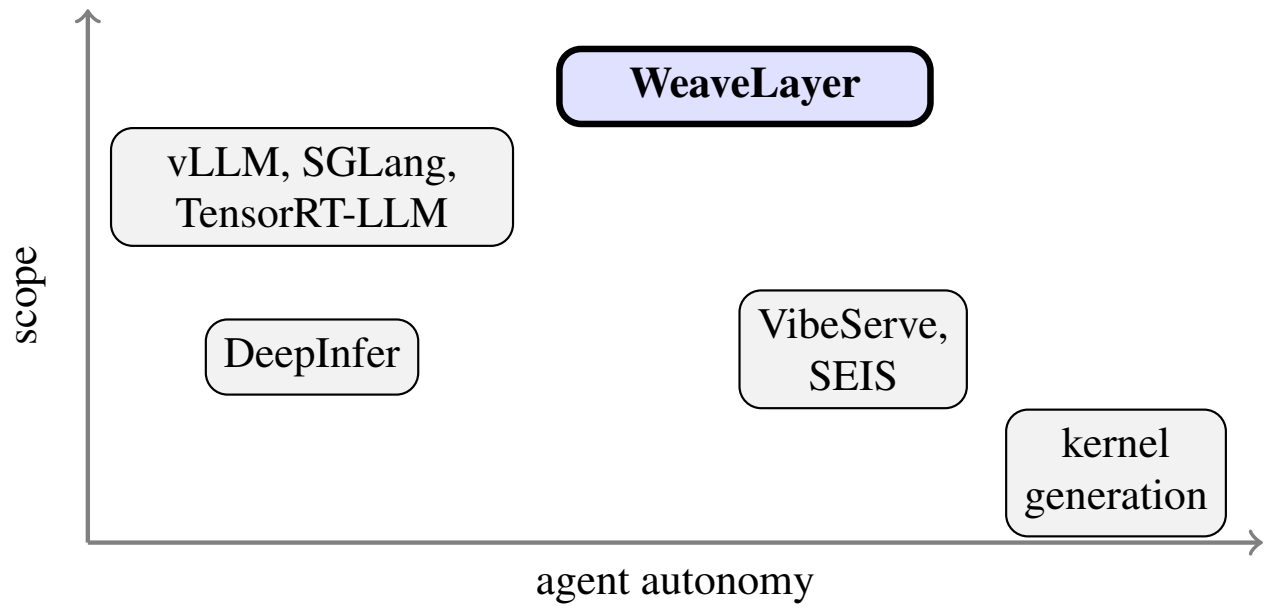
\begin{figure}[t]
\centering
\resizebox{\columnwidth}{!}{
\begin{tikzpicture}[font=\footnotesize, every node/.style={align=center}]
  \draw[->, thick, gray] (0,0) -- (7.6,0);
  \node[anchor=north] at (3.8,-0.05) {agent autonomy};
  \draw[->, thick, gray] (0,0) -- (0,3.45);
  \node[rotate=90, anchor=south] at (-0.15,1.6) {scope};
  \node[draw, rounded corners, fill=gray!10, minimum width=2.6cm] (cf) at (1.45,2.3) {vLLM, SGLang,\\TensorRT-LLM};
  \node[draw, rounded corners, fill=gray!10] (di) at (1.45,1.2) {DeepInfer};
  \node[draw, rounded corners, fill=gray!10] (vs) at (4.95,1.25) {VibeServe,\\SEIS};
  \node[draw, rounded corners, fill=gray!10] (kg) at (6.65,0.45) {kernel\\generation};
  \node[draw, very thick, rounded corners, fill=blue!12, minimum width=2.4cm] (wl) at (4.25,2.95) {\textbf{WeaveLayer}};
\end{tikzpicture}}
\caption{Where WeaveLayer sits. The horizontal axis is agent autonomy, that is, how much of the development agents do without a human; the vertical axis is the scope of what is built: one kernel, a serving stack for one deployment, or a general-purpose framework. Traditional frameworks are general-purpose and human-reviewed; agent-led systems so far build one deployment or one kernel at a time. WeaveLayer is general-purpose and agent-led, with the human owning direction, architecture and key modules; it sits above the traditional frameworks because it is not limited to one type of model.}\label{fig:1}
\end{figure}

WeaveLayer is a framework built this way (Fig.~\ref{fig:1} places it among related systems). The engineer sets direction, owns the architecture and code taste, reviews the modules they care about and settles what agent review cannot, but does not routinely review changes line by line. Coding agents write, review, debug and refactor the code.

Two ideas make this tractable:

\begin{enumerate}
\item A \emph{development method} (\S\ref{sec:4}). Its rules go with human nature instead of against it: the engineer reads only what they care about and independent agents review the rest, code expands by branching and then contracts by refactoring, and users get fewer guarantees and are asked for more. In addition, testing is optimized as the new bottleneck, and inference know-how is distilled into skills tested by blind replay.
\item A \emph{design that serves this method} (\S\ref{sec:3}): AI acts as the compiler and code is the IR; Ops are self-contained, so the runtime is model-agnostic and most model work stays local.
\end{enumerate}

On InferenceX AgentX~\cite{inferencex} with DeepSeek-V4.1-Flash on GB300 (\S\ref{sec:5}), two months after the model's release, every official vLLM and SGLang aggregated result is matched or exceeded on both axes by a measured WeaveLayer result using a parallelism and concurrency configuration the competitors also ran (interactivity is higher at every point; throughput is higher or, within run-to-run variation, at parity). At equal interactivity WeaveLayer's aggregated frontier delivers a median of 144\% more throughput per GPU than vLLM's and 70\% more than SGLang's; in disaggregated serving, its frontier leads by a median of 15\% and 21\%; and with aggregated configurations of its own, WeaveLayer further extends the highest throughput by 80\% and the highest interactivity by 21\% beyond the best aggregated vLLM or SGLang result. WeaveLayer builds on ideas from SGLang, vLLM and TensorRT-LLM and on kernel libraries such as FlashInfer~\cite{flashinfer} and DeepGEMM~\cite{deepgemm}. We contribute:

\begin{enumerate}
\item a development method for agent-written infrastructure without routine human review;
\item a framework design in which AI is the compiler and code is the IR, and self-contained Ops keep the runtime model-agnostic;
\item an implementation that covers seven modalities and leads the official vLLM and SGLang results on InferenceX AgentX with DeepSeek-V4.1-Flash.
\end{enumerate}

\section{Background and Motivation}\label{sec:2}

\textbf{Scope of inference frameworks.} Inference frameworks can be classified along two dimensions: how broad their application domain is, and how specific the model architectures they support are (Table~\ref{tab:1}). TensorRT~\cite{tensorrt} is general on both: it compiles general compute graphs from any domain. TensorRT-LLM, SGLang and vLLM are specific on both: they mainly target LLMs and give each model family an explicit implementation. Single-model engines, whether hand-built (DeepInfer~\cite{deepinfer}) or agent-built (VibeServe~\cite{vibeserve}, SEIS~\cite{seis}), are narrower still: one domain and one model. WeaveLayer is general in domain and specific in models: one framework serves LLM, vision-language, speech, omni, embedding, image and video models, and every model family gets an explicit, fully optimized implementation instead of one generated by a general graph compiler. Both are possible together because model architectures are converging on a few patterns (attention, MoE, vision encoders, diffusion blocks), and because domain-specific logic is encapsulated in Ops and orchestrators while the runtime stays general (\S\ref{sec:3}).

\begin{table}[t]
\centering\small
\caption{Inference frameworks by domain coverage and model coverage.}\label{tab:1}
\begin{tabularx}{\columnwidth}{>{\raggedright\arraybackslash}Xll}
\toprule
\textbf{System} & \textbf{Domain coverage} & \textbf{Model coverage} \\ \midrule
TensorRT & General & General compute graphs \\
TensorRT-LLM, SGLang, vLLM & Mainly LLM & Specific model families \\
DeepInfer, VibeServe, SEIS & Specific (LLM) & One model \\
WeaveLayer & General & Specific model families \\
\bottomrule
\end{tabularx}
\end{table}

\textbf{Why a general-purpose framework pays off.} Most of an inference service is model-agnostic: the server, scheduler, model runner, caches, speculative decoding, graph capture and disaggregation. Models also share most of their operators: across WeaveLayer's 19 model packages, a median of 88\% of the operators a model uses, fused operators included, are also used by another model, of the same modality or a different one. A per-deployment system rebuilds or re-adapts this common code for each target; a general-purpose framework builds it once, and every fix reaches every model that uses it.

\textbf{Why a general-purpose framework is hard for agents.} First, the codebase is large: hundreds of thousands of lines shared by many models, far more than an agent can keep in view, so a change easily duplicates or conflicts with code its author never read. Second, one change can affect every model: a graph or stream change in the runner touches all of them, and its effect may show only under load on one model. Third, feedback is slow: one formal AgentX run takes about two hours end to end. In a traditional framework human reviewers guard against the first two, and the third is simply endured; WeaveLayer answers them with a design that keeps each task's region small (\S\ref{sec:3}), independent agent review (\S\ref{sec:4.2}) and faster testing (\S\ref{sec:4.8}), respectively.

\textbf{Relation to compilers.} Deep learning compilers lower an IR through pattern-matching passes~\cite{tvm,xla}, which need new rules for each structural variant: a moved normalization, an extra residual, a different activation or quantization layout. WeaveLayer treats model code as the IR and lowers it step by step, with AI as the compiler: an agent does not need an exact match, because it understands what a piece of code does and recognizes the same pattern across its variants. The cost is a formal IR's guarantees: each step must instead be validated (\S\ref{sec:3.3}).

\section{Framework Design}\label{sec:3}

The human set WeaveLayer's architecture to serve the development method (\S\ref{sec:4}): every agent task gets a small, well-defined region. The name WeaveLayer comes from an ideal: a model of any type is just a weave of layers (Ops).

\subsection{Architecture overview}\label{sec:3.1}

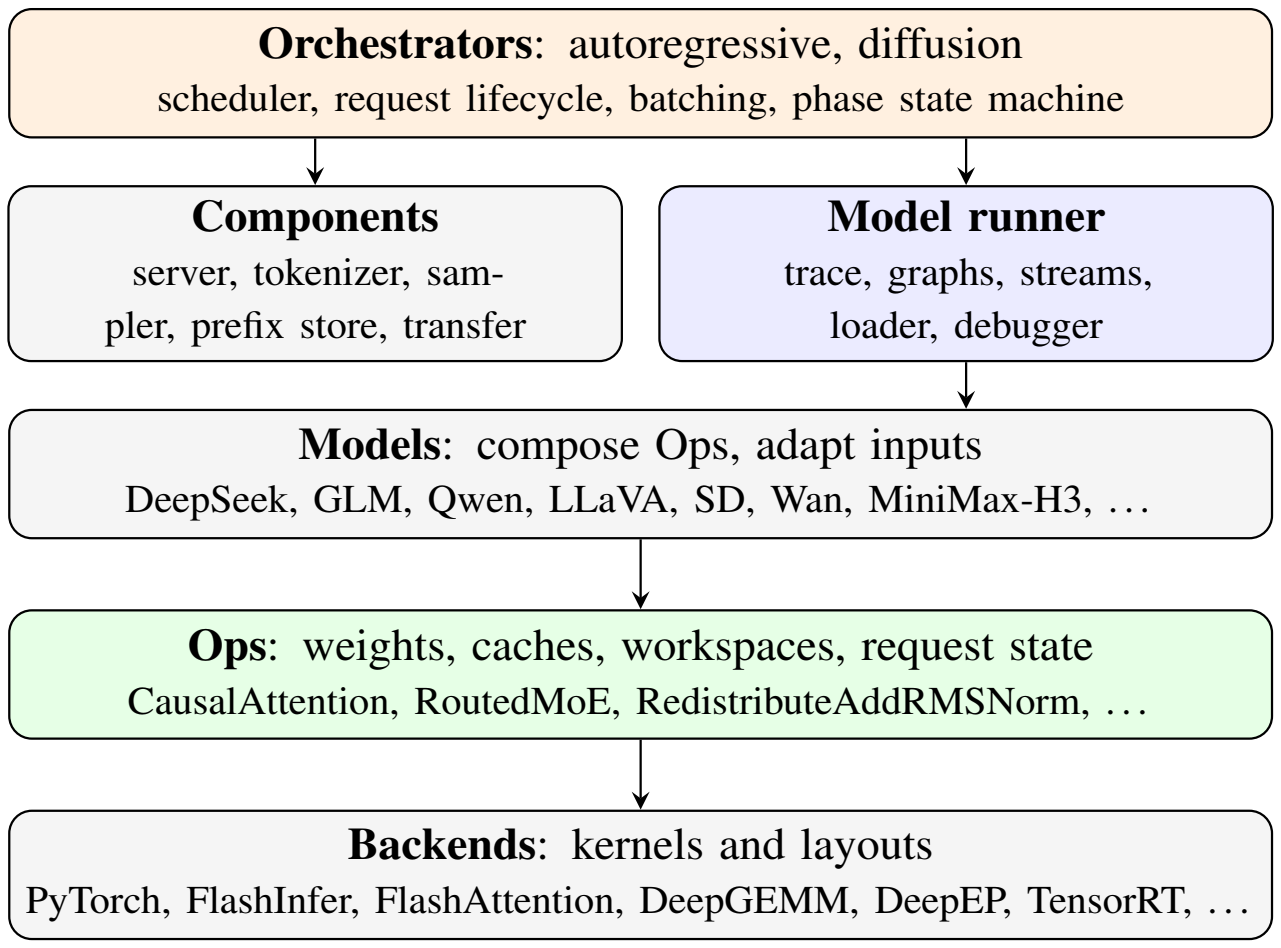
\begin{figure}[t]
\centering
\resizebox{\columnwidth}{!}{
\begin{tikzpicture}[font=\footnotesize, L/.style={draw, rounded corners, align=center, text width=#1, inner sep=2.5pt, minimum height=8mm}, >=stealth]
  \node[L=7.7cm, fill=orange!12] (o) at (0,4.3) {\textbf{Orchestrators}: autoregressive, diffusion\\{\scriptsize scheduler, request lifecycle, batching, phase state machine}};
  \node[L=3.65cm, fill=gray!8] (c) at (-2.03,3.05) {\textbf{Components}\\{\scriptsize server, tokenizer, sampler, prefix store, transfer}};
  \node[L=3.65cm, fill=blue!8] (r) at (2.03,3.05) {\textbf{Model runner}\\{\scriptsize trace, graphs, streams, loader, debugger}};
  \node[L=7.7cm, fill=gray!8] (m) at (0,1.8) {\textbf{Models}: compose Ops, adapt inputs\\{\scriptsize DeepSeek, GLM, Qwen, LLaVA, SD, Wan, MiniMax-H3, \dots}};
  \node[L=7.7cm, fill=green!10] (op) at (0,0.55) {\textbf{Ops}: weights, caches, workspaces, request state\\{\scriptsize CausalAttention, RoutedMoE, RedistributeAddRMSNorm, \dots}};
  \node[L=7.7cm, fill=gray!8] (b) at (0,-0.7) {\textbf{Backends}: kernels and layouts\\{\scriptsize PyTorch, FlashInfer, FlashAttention, DeepGEMM, DeepEP, TensorRT, \dots}};
  \draw[->] (o.south -| c.north) -- (c.north); \draw[->] (o.south -| r.north) -- (r.north);
  \draw[->] (r.south) -- (r.south |- m.north); \draw[->] (m) -- (op); \draw[->] (op) -- (b);
\end{tikzpicture}}
\caption{Layering and responsibilities. Arrows show the only allowed call direction. Orchestrators own the request lifecycle, batching and phase selection; components talk only through the orchestrator; the model runner owns model-independent execution (trace, graphs, streams, debugging) and imports no model and no backend; models compose Ops; Ops and backends own kernels, layouts, caches, workspaces and request state.}\label{fig:3}
\end{figure}

The dependency direction is fixed (Fig.~\ref{fig:3}), and each layer is a composition of the layer below it. An \emph{orchestrator} composes components and one or more model runners, coordinated by a scheduler state machine; it owns the serving loop. A \emph{model runner} is generic: it runs a model's flat forward and manages initialization, graphs and streams. A \emph{model} is a composition of Ops, and each \emph{Op} is bound to one selected backend, which does the computation; a fused Op is simply another Op.

\subsection{Strong encapsulation}\label{sec:3.2}

In traditional frameworks, concepts that only a particular operator or modality needs sit in the upper layers of the framework: in vLLM~\cite{vllm} and SGLang~\cite{sglang}, for example, the KV cache and the LLM scheduler are both part of the framework core, which limits how far the framework extends to models that do not use them. WeaveLayer instead keeps the upper layers independent of such concepts through strong encapsulation: this makes the framework more general and extensible, and it lets agents work within firmer module boundaries, so a change affects fewer unrelated parts.

\textbf{Ops are self-contained.} An Op owns all of its state and is responsible for initializing it (\S\ref{sec:3.4}) and cleaning it up: the KV cache and prefill/decode differences, for example, live in the causal-attention Op. The runtime therefore does not understand attention, KV caches or expert routing, imports no specific backend and never branches on model family. In the other direction, an Op never sees the scheduler or the runner; it sees only its parameters, its inputs and the user configuration, which is global, frozen once parsed and read directly by every module. Ops that hold per-request state---such as attention KV caches or recurrent state---expose a uniform, payload-opaque state lifecycle to the runtime (for capacity reservation, cleanup, prefix reuse and cross-instance transfer); the scheduler and runner coordinate request lifetimes, prefix keys and state movement through this generic contract without knowing KV layouts or attention semantics.

\textbf{Orchestrators are divided by overall flow.} An orchestrator assembles components and model runners into one complete serving flow, and there are currently two. \texttt{AutoregressiveGeneration} calls, in its main loop, the request receiver, scheduler, tokenizer, model runners, sampler, detokenizer and output; it serves LLMs, vision-language models (VLMs), speech recognition (ASR) and embedding models. \texttt{DiffusionGeneration} combines a request queue, a diffusion scheduler, the denoising steps and media output; it serves image and video generation. The scheduler belongs to the orchestrator layer, so LLM scheduling exists only inside the autoregressive orchestrator. Components and model runners implement multi-GPU and multi-node parallelism internally, so the orchestrator's loop is the same on every rank and a new parallel layout needs no new orchestrator. Disaggregation needs none either: the same orchestrator runs as either a prefill instance or a decode instance.

\subsection{AI as the compiler, code as the IR}\label{sec:3.3}

In WeaveLayer the AI agent is the compiler; this is not a metaphor but the actual development process. The agent works from four inputs: (1) the Hugging Face configuration and weights; (2) the current model code; (3) the skills, which hold the rules for passes, debugging and validation; and (4) the correctness and performance results measured after the previous step, which tell it whether that step held and what to do next. It first writes a reference implementation with every Op on the PyTorch backend. Eight passes currently follow, each validated before the next: parallelism, quantization, backend selection, fusion, multi-stream execution, CUDA Graphs, overlap scheduling and profile-guided optimization. New problems met on the way are distilled back into skills.

Code is the IR for three reasons: (1) it is what agents, like humans, read and rewrite best, whereas IRs such as SSA form trade readability for analyzability by a traditional compiler; (2) what inference optimization changes (operator boundaries, backends, precision, communication, graph capture) can all be written in code; and (3) lowering into a second IR would add a layer to maintain and debug. Models are written in an IR-like style (Listing~\ref{lst:qwen}) so that agents can optimize them easily.

In how many forms a model exists, WeaveLayer sits between two traditional designs: an eager framework runs every variant through one model definition, and a graph compiler generates a separate execution graph for each variant. WeaveLayer allows one reference implementation and one or more production implementations per model.

\emph{Ops are declared where they are called}: each Op is declared and wired on the line that calls it, \texttt{outputs = Op(params, backend=..., op\_id=...)(inputs)}. This line names the operator, parameters, backend, a stable identity, the inputs and the outputs, which PyTorch splits between \texttt{\_\_init\_\_} and \texttt{forward}. This makes transformations easy to apply: changing an Op's backend or precision, or fusing it, is an edit in this one place. The Op itself is built at its first execution (\S\ref{sec:3.4}).

\emph{Flat model structure}: a model is a flat composition of Ops, not a nest of modules. Its forward is the Op calls written out one after another inside the layer loop, with no nested execution modules such as attention, MoE or block, so reading one forward function shows every Op the model runs and in what order. Fusing across module boundaries is therefore a local edit, whereas in a traditional architecture of nested modules such cross-module optimizations are hard to express; in Listing~\ref{lst:qwen}, each layer's all-reduce, residual add and following RMSNorm fuse into one \texttt{RedistributeAddRMSNorm} call, even where a nested design would have a block boundary between them.

\emph{Region markers}: the model code marks graph regions and streams with region markers such as \texttt{CUDAGraphStart/\allowbreak{}End} and \texttt{StreamFork/\allowbreak{}Enter/\allowbreak{}End/\allowbreak{}Wait}. A marker need not name any tensors explicitly, because the buffers and dependencies of the region or stream it marks are derived (\S\ref{sec:3.5}).

\emph{No implicit rewriting}: model code executes eagerly as written. Nothing rewrites the computation graph implicitly, as traditional ahead-of-time compilation does, and a CUDA Graph is only a recording of this same code running. Every transformation's result is therefore visible in the code, which makes the system easier to debug and understand.

\begin{lstlisting}[language=Python, float=t, caption={Qwen3.5-397B-A17B MoE production forward (abridged).}, label=lst:qwen]
CUDAGraphStart("decode_full", when=Phase("decode"))
h = Embedding(op_id="embed", backend="torch")(input_ids)
normed = RMSNorm(op_id="b0.norm", backend="flashinfer")(h)
CUDAGraphStart("seg.0", when=Phase("prefill"))
for i in range(spec.num_hidden_layers):
    res = h
    q, k, v = MultiMatmul(op_id=f"b{i}.qkv_proj",
        output_mode="split", backend="torch")(normed)
    ...                        # split, head norms, RoPE
    CUDAGraphEnd(f"seg.{i}")   # attention stays eager
    out = CausalAttention(op_id=f"b{i}.attn",
        parallel_axis="attn_tp",
        backend="flashinfer_auto")(q, k, v, ctx)
    CUDAGraphStart(f"seg.{i+1}", when=Phase("prefill"))
    out = Matmul(op_id=f"b{i}.o_proj",
        backend="flashinfer_quantized")(out)
    res, x = RedistributeAddRMSNorm(op_id=f"b{i}.post_ar",
        axis="attn_tp", backend="flashinfer")(res, out)
    StreamFork(f"b{i}.routed")
    shared = SharedExpertMLP(op_id=f"b{i}.shared",
        backend="flashinfer_quantized")(x)  # main stream
    StreamEnter(f"b{i}.routed")             # side stream
    routed = RoutedMoE(op_id=f"b{i}.routed",
        expert_parallel_axis="moe_ep",
        backend="flashinfer_quantized")(x)
    StreamEnd(f"b{i}.routed")
    StreamWait(f"b{i}.routed")
    out = Add(op_id=f"b{i}.sum", backend="torch")(
        routed, shared)
    h, normed = RedistributeAddRMSNorm(op_id=f"b{i}.out_ar",
        axis="moe_tp", backend="flashinfer")(res, out)
CUDAGraphEnd(f"seg.{spec.num_hidden_layers}")
CUDAGraphEnd("decode_full")
\end{lstlisting}

\subsection{Run, initialize and trace in one forward}\label{sec:3.4}

Initialization is one complete run of the model's eager forward: at service start the runner calls the model's ordinary \texttt{forward} for each entry point (prefill, decode, verification) with the largest legal input. This one forward does two things: it constructs every Op, and it records the model's dataflow graph.

\emph{Constructing Ops}: the first execution of each call site constructs the Op with the backend named in the code; seeing its real inputs and the frozen configuration, the Op prepares everything at once: weight layouts, workspaces, KV cache, communication handles, and the compilation and autotuning of its kernels. The constructed Op is cached, and later calls read it and run it directly. Such a real execution also exposes run-time problems early and yields run-time information, such as timings, at initialization.

\emph{Recording the dataflow graph}: during the same forward a recorder records the inputs and outputs of every Op call and builds from them a dataflow graph of how the calls connect. WeaveLayer thus keeps the readability and debuggability of eager code and also has the dataflow information that otherwise only a compiler has, which the region markers, among other uses, rely on (\S\ref{sec:3.5}). This dataflow graph only supplies read-only information; it is not rewritten or transformed, as it would be in a traditional compiler.

The cost of this approach is that, like traditional static-graph compilation, it does not support dynamic control flow: a model cannot choose at run time between branches that contain different Ops. Ways to address this include expressing the branch as a region with a condition (\S\ref{sec:3.5}), handling it inside one Op's backend, or deferring the branch's initialization to its first real use.

\subsection{Region markers}\label{sec:3.5}

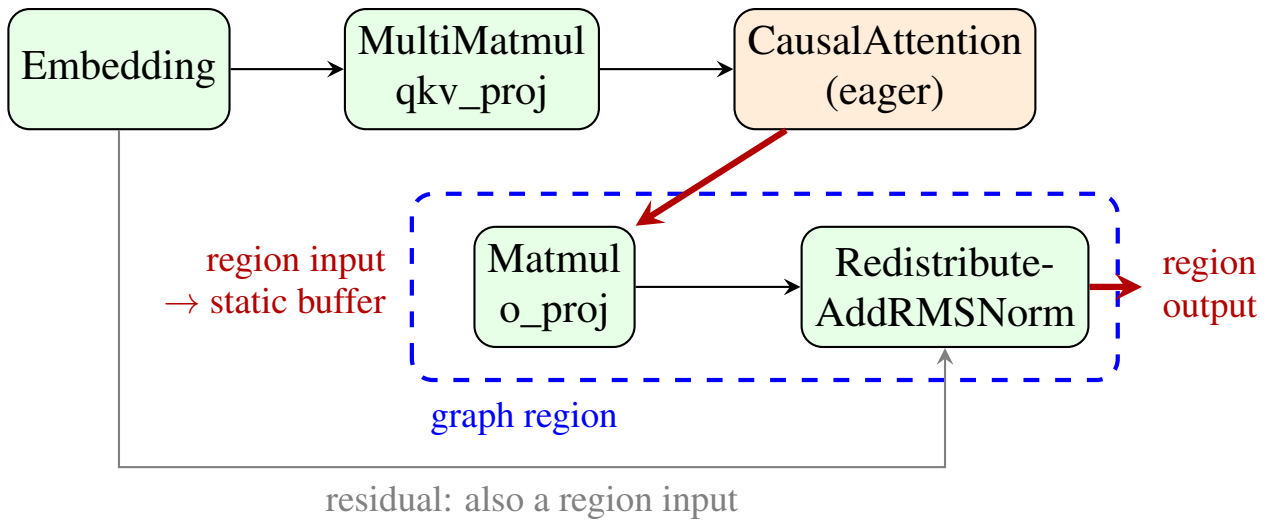
\begin{figure}[t]
\centering
\resizebox{\columnwidth}{!}{
\begin{tikzpicture}[font=\footnotesize, op/.style={draw, rounded corners, fill=green!10, minimum height=8mm, align=center, inner sep=2.5pt}, >=stealth]
  \node[op] (e) at (0,1.45) {Embedding};
  \node[op] (q) at (2.35,1.45) {MultiMatmul\\qkv\_proj};
  \node[op, fill=orange!15] (a) at (5.1,1.45) {CausalAttention\\(eager)};
  \node[op] (o) at (2.9,0) {Matmul\\o\_proj};
  \node[op] (n) at (5.5,0) {Redistribute-\\AddRMSNorm};
  \draw[dashed, blue, thick, rounded corners] (1.95,-0.62) rectangle (6.65,0.62);
  \node[blue, anchor=north west, font=\scriptsize] at (1.95,-0.64) {graph region};
  \draw[->] (e) -- (q); \draw[->] (q) -- (a);
  \draw[->, very thick, red!70!black] (a.south west) ++(0.35,0) -- (o.north east);
  \node[red!70!black, align=right, anchor=east, font=\scriptsize] at (1.9,0.05) {region input\\$\rightarrow$ static buffer};
  \draw[->] (o) -- (n);
  \draw[->, very thick, red!70!black] (n.east) -- ++(0.35,0) node[right, align=left, font=\scriptsize] {region\\output};
  \draw[->, gray] (e.south) -- (0,-1.2) -| node[pos=0.25, below, font=\scriptsize] {residual: also a region input} (n.south);
\end{tikzpicture}}
\caption{One region delimited by region markers on the dataflow graph (abridged from Listing~\ref{lst:qwen}). Values produced outside the region and consumed inside it, including the residual, become region inputs copied into static buffers; values consumed after the region become region outputs.}\label{fig:4}
\end{figure}

While initialization records the dataflow graph (\S\ref{sec:3.4}), it also records the positions of the region markers; the positions of each pair of markers delimit one region of that graph. The region's inputs and outputs are derived from that graph: its inputs are the values consumed inside but produced outside, and its outputs are those produced inside and consumed outside (Fig.~\ref{fig:4}). This is why a marker names no tensors.

\emph{CUDA Graphs}: \texttt{CUDAGraphStart/\allowbreak{}End} mark a stretch of computation to be captured as a CUDA Graph. Each region input gets a fixed-address static buffer. Capture runs the same model code: \texttt{CUDAGraphStart} copies the live inputs into the static buffers and begins capture, and \texttt{CUDAGraphEnd} ends it. On replay, \texttt{CUDAGraphStart} copies the inputs in the same way and skips the Ops inside the region, and \texttt{CUDAGraphEnd} runs the whole graph; replaying a whole entry directly, bypassing the \texttt{forward} function, is also supported.

\emph{Multiple streams}: \texttt{StreamFork/\allowbreak{}Enter/\allowbreak{}End/\allowbreak{}Wait} mark a stretch of computation that can run in parallel with the main stream. \texttt{StreamFork} opens an auxiliary stream, the Ops after \texttt{StreamEnter} run on it, \texttt{StreamEnd} ends the stretch, and \texttt{StreamWait} joins it before a later Op uses its outputs. Which events the two streams must wait on is likewise derived from the dataflow graph and is captured into the CUDA Graph. In Listing~\ref{lst:qwen} the shared-expert MLP and the routed MoE run in parallel on two streams in this way.

A marker can carry a condition that states the phase in which it applies, such as prefill or decode. Decode captures the entire entry (\texttt{decode\_full} in Listing~\ref{lst:qwen}) and replays it directly, while prefill usually uses piecewise graphs (\texttt{when=Phase("prefill")}): dynamic Ops, such as attention over ragged batches, stay outside the regions and run eagerly at the real token length.

\subsection{Extensibility}\label{sec:3.6}

The architecture and infrastructure above are independent of any particular model or modality, so extending the framework is mostly additive. Supporting a new model family in an existing scenario usually needs only new model code and a Hugging Face weight mapping; the passes apply unchanged because they act on Op calls. A new scenario mostly adds Ops, a loader and a few components, such as a codec for speech, a pooler for embeddings or a latent scheduler for diffusion; a new orchestrator is needed only when the overall flow differs. \S\ref{sec:5.4} measures how local these changes were.

\section{Development Method}\label{sec:4}

\textbf{Rules that go with human nature.} Traditional development rules go against human nature; ours go with it. People are lazy, short-sighted and prone to procrastination: they prefer getting the immediate feature working over designing abstractions for the future; they focus on the part they are changing rather than reading and reviewing all of the code; and non-urgent work such as refactoring is always put off. Traditional engineering asks people to overcome this nature (design abstractions first, review every line, clean up before merging) because hand-written code is expensive to change and rework costs too much. With agents, writing, refactoring and reviewing code cost orders of magnitude less, so these constraints are no longer needed. The method starts from what agents are good and bad at, which sets the division of labor (\S\ref{sec:4.1}), and then adopts rules that go with human nature (\S\ref{sec:4.2}--\S\ref{sec:4.5}).

\subsection{Division of labor}\label{sec:4.1}

The division of labor follows agents' strengths and weaknesses (Table~\ref{tab:2}). The human owns direction, priorities, product judgment and architecture, reviews key modules and settles what agent review cannot. Architecture is controlled through design documents: the human states an idea, an agent writes a design document, the human reviews it, and only then do agents implement it and keep the document up to date (Fig.~\ref{fig:2}, Appendix~\ref{app:D}). Coding, review, debugging and test selection go to agents, because humans are the slowest step in any loop they sit in; the project forbids hand-written code, so that nothing bypasses its rules and skills. Even so, agents could not develop a framework this complex alone; the human steps in regularly to set direction and correct mistakes.

\begin{table*}[t]
\centering\small
\caption{Agent strengths and weaknesses, and the project's response. The first four rows are strengths; the rest are weaknesses.}\label{tab:2}
\begin{tabularx}{\textwidth}{p{0.36\textwidth}X}
\toprule
\textbf{Agents are \dots{}} & \textbf{Response} \\ \midrule
far faster than humans at reading and writing code & Take the human out of routine loops: review, bug fixing, bisection and test selection go to agents; develop on many branches in parallel and let agents merge them \\
broader in knowledge than any individual, and good at integrating known ideas & Learn continuously from SGLang, vLLM and TensorRT-LLM; implement mature techniques (overlap scheduling, chunked prefill, disaggregation, speculative decoding, communication--norm fusion) quickly \\
good at well-defined, well-structured, explicit problems, such as importing a Hugging Face model & Confine agent work to well-bounded tasks through encapsulated Ops and clear boundaries of responsibility (\S\ref{sec:3}) \\
untroubled by tool complexity & Use and create many tools freely: test selectors, run watchers, trace checkers \\
poor at genuinely new ideas, such as a new architecture or a new optimization & The human supplies the ideas and owns the architecture through design documents \\
passive: cleanup, refactoring, conflict detection and skill updates happen only on request & Turn initiative into rules: each is a review angle or a project rule \\
myopic: workarounds, special cases, downstream regressions & Independent agent review; risk-scaled gates \\
over-compliant: unreasonable instructions are executed literally & Turn ideas into design docs before coding so bad premises surface early; rely on written architectural/fairness rules and independent review to flag conflicts rather than deferring to the prompt \\
quick to satisfy a check vacuously & Written success criteria and forbidden shortcuts; rules for checks themselves \\
weak at long-term memory & State kept in files; lessons distilled into skills that must pass blind replay \\
weak where knowledge is tacit (backend integration, tuning, competitors' effective settings) & The human steps in and has agents distill the experience into skills \\
\bottomrule
\end{tabularx}
\end{table*}

\subsection{Read selectively}\label{sec:4.2}

The human focuses on the modules they care about and on design documents; for everything else, the first requirement is that agents make it work. The human does not review every change line by line either: that goes to an independent agent reviewer, and tests ensure quality.

\textbf{Independent agent review.} Independent review supplies the initiative that the agent writing a change lacks. Among the weaknesses of today's agents (Table~\ref{tab:2}), two matter here: agents are passive and short-sighted. Even when they are capable of code cleanup, architecture improvement, feature-conflict detection, code reuse or skill updates, they rarely do these on their own initiative, and an agent that is implementing a feature writes workarounds and special cases and overlooks downstream effects. The capability is there; they simply do not act unless asked. So initiative is turned into a rule: before a change is merged, a fresh agent that did not write it reviews it from exactly these angles and returns approve or request-changes, and the author fixes and asks again. This review is not a formality: two thirds of the recorded review verdicts (119 of 178) asked for changes or attached conditions (\S\ref{sec:5.6}).

\textbf{Telling good code from bad without reading it.} Even without understanding the details, a human can spot bad code through \emph{code taste}. Oversized files, overly long functions and too many parameters are all warning signs, and none of them requires following the logic. Once the human spots one, an agent refactors the code. This is how one person can keep control of a codebase far larger than they can read. Nor does the human chase perfection in any one change, because code is refactored regularly.

\subsection{Expand, then contract}\label{sec:4.3}

Contrary to the conventional practice of designing abstractions first, we let agents first write duplicated, branchy code; once the shared pattern is visible, agents refactor it into an abstraction. Abstractions extracted from real branches capture what the branches actually share, whereas abstractions designed in advance are guesses. Deferring the contraction also means that a later, stronger model can do it.

\textbf{Continuous refactoring.} Refactoring goes on all the time: in small steps and top-down, so that temporary mess stays inside low-level modules such as one operator backend. Two things make continuous refactoring feasible. First, with agents, refactoring is cheap and keeps getting cheaper as they improve: for example, one refactoring that split the model runner changed 128 files, and twelve configurations executed in exactly the same way before and after it. Second, the incompatibility it causes does less harm (\S\ref{sec:4.5}).

\subsection{Reuse or specialize}\label{sec:4.4}

WeaveLayer extracts shared modules and specializes only the parts that differ; it does not duplicate code on purpose. Per-deployment engines~\cite{vibeserve,deepinfer} do. That isolates each change and its tests to one deployment and lets each scenario be optimized to the extreme, but each engine rebuilds largely model-agnostic components such as the server, scheduler, runner, caches and speculative decoding, and every copy must receive the same fix. In our reading the optimizations they report are ones a general-purpose framework can also make without giving up reuse, and WeaveLayer's results (\S\ref{sec:5}) support this: it shares these components across all its models and is still optimized to the frontier.

The line between reuse and specialization is not drawn in advance; it comes from expanding, then contracting (\S\ref{sec:4.3}): features are first built with branches, and when an area bloats, agents separate the common part from the specialized one. What must be prevented is specialized code leaking into common modules; encapsulation (\S\ref{sec:3}) and continuous refactoring exist for that.

\subsection{Fewer guarantees, more demands on users}\label{sec:4.5}

WeaveLayer makes no compatibility guarantees: users adapt to architecture and API changes, which agents make far cheaper than before, and a compatibility burden is a main reason traditional frameworks evolve slowly. Users are also expected to fix what they hit, with an agent locating, testing and merging the fix; as coding agents raise each user's engineering capability, the boundary between user and developer blurs, and every user becomes a potential developer. At community scale, the user base thus acts as a distributed hardware and agent cluster---exercising the codebase across diverse hardware, models and workloads and returning tested fixes, which directly eases the testing bottleneck (\S\ref{sec:4.8}). Users who need stable APIs, however, are better served by a mature framework.

\subsection{Inference skills and blind replay}\label{sec:4.6}

Skills are how inference engineers put their own experience into the framework. We do not build a generic code-review-test workflow framework: it is not specific to inference frameworks, and the agent tools are advancing quickly there. With stronger agents, much of what such a workflow provides can be achieved with skills alone. What inference engineers can contribute, and what keeps its value, is inference know-how: backend integration, parallelism, quantization, CUDA Graphs, multi-stream execution, correctness debugging and profiling. It lives in 107 skill documents in the repository---primarily written and maintained by agents, distilling both human guidance and lessons from agents' own debugging and optimization runs---and is improved like code. A new lesson enters a skill only if it was costly to rediscover, survives a change of model, kernel library or scheduler, and passes blind replay.

\textbf{Admitting lessons by blind replay.} Every line of a skill affects all later agents, and a lesson that reads well may still not help, so we test lessons the way one tests a model. A real past case is frozen as it was before its answer was known; two groups of agents, one with the current skills and one with the lesson added, replay it independently, and separate scorers grade their anonymized outputs. The lesson is kept only if the group with it wins on a case that did not inform the lesson. For example, in one series of such tests 3 of 22 candidate lessons were kept (Table~\ref{tab:4}); most failed because existing skills already led agents to the answer, because the agents never opened the skill file that contained the lesson, or because they read the lesson and did no better. Whole skills are revised in the same way: the effort-estimation skill over-quoted task durations by a median of 5.1$\times$ in its first version, and by 2.5$\times$ on held-out tasks after three blind revisions (Appendix~\ref{app:A}).

\subsection{Guarding against reward hacking}\label{sec:4.7}

Agents tend to satisfy the check or metric they are given, not the intent behind it~\cite{concreteproblems,metrrewardhacking}, and the project guards against this with two kinds of rules: one bans the moves that make a failing change pass, and the other constrains the checks themselves. The banned moves fall into three groups. \emph{Weakening the check}: skipping or relaxing tests, or shrinking the problem (shapes, layers, requests, concurrency or context). \emph{Testing something other than what is served}: changing dtype, backend, graph mode or production flags, or using dummy weights for accuracy or final performance. \emph{Hiding the failure}: falling back silently to a slower path, or adding a model-specific branch to a generic runner.

What these rules miss is the \emph{vacuous pass}: a check that passes without having checked anything. A bitwise comparison passes when both outputs are empty, and a test run reports no failure when every test in it was skipped. The second kind of rule therefore requires each check to show that it did real work: a comparison must assert that its outputs are non-empty and of the expected length; a test run in which no test actually executed counts as a failure; and a check must fail when run on a deliberately broken version of the code.

\textbf{Benchmark rules.} Benchmarking with agents needs the same care, because a throughput number is easy to game. We follow the InferenceX benchmark's rules (Appendix~\ref{app:C}). First, the speculative acceptance length is forced, so nothing that would lower real acceptance may change: sampling stays at the serving default, the drafter never runs at lower precision, and the code does all the work real serving does, with only the accept decision simulated. Second, expert load balancing is dynamic only, with no placement fitted offline. Third, every configuration must pass an accuracy gate on the full GSM8K test set. So that a performance difference comes from the implementation and not from the configuration, we additionally require that a comparison against the latest official result use that result's parallel layout and concurrency.

\subsection{Testing as the new bottleneck}\label{sec:4.8}

Once humans leave the writing and review loop, testing is the slowest step (\S\ref{sec:2}): a formal AgentX run takes about two hours end to end, including the 3{,}600 s measurement the benchmark requires. We cut the cost of testing in three ways.

\emph{Cheaper runs.} A change is developed on aggregated serving first and moved to disaggregated serving only once it holds there, because each disaggregated iteration costs far more time and machines. Before any formal run it is screened with dummy weights, a dummy KV cache, a subset of layers, balanced expert routing, loads that exercise only prefill or only decode, and small benchmarks; such a screening run takes about five minutes. Screening only filters changes; its numbers are never reported as results (\S\ref{sec:4.7}).

\emph{Fewer runs.} A change pays only for the checks its risk calls for. A test selector runs only the test files the change can affect: about a minute for a narrow change, and the whole CPU suite (about 9{,}150 tests, 20 minutes on one node) for a change to widely imported code. One run tests several changes. We also accept a small chance that a merged change breaks a test, for example by not rerunning already-passed tests after a rebase, because an agent can quickly locate the cause by analysis or bisection, then revert or fix it.

\emph{Fewer tests.} Agents tend to add more tests than are needed, so the project's rules limit them: a test checks what a module does, not its internals; one composite test covers several features; and a test that a broader one already covers is removed.

\section{Evaluation}\label{sec:5}\label{sec:replay}

We ask five questions. How does WeaveLayer compare with vLLM and SGLang on their flagship benchmark, and which mechanisms matter (\S\ref{sec:5.2})? How does it do on other models (\S\ref{sec:5.3})? How broad is it, and how fast are new models added (\S\ref{sec:5.4})? What fails when agents build infrastructure (\S\ref{sec:5.5})? And what do the development records show about review and gates (\S\ref{sec:5.6})?

\subsection{Setup}\label{sec:5.1}

\textbf{Benchmark and model.} InferenceX AgentX~\cite{inferencex} replays multi-turn agentic conversations (9{,}843 conversations, 98{,}827 requests) against a server configured for a 1M-token context, with thinking on. Prompts are long and repetitive: median input lengths range from 88K to 138K tokens across WeaveLayer's aggregated runs and median outputs from 363 to 552, and the client estimates 97--98\% potential prefix reuse. We use DeepSeek-V4.1-Flash on GB300 NVL72 systems. Speculative decoding uses DSpark, DeepSeek-V4.1's draft model, on all systems, drafting five tokens per step with the forced acceptance length of 3.51 that the benchmark sets for this draft length; only the accept decision is simulated, while drafting, verification, sampling and KV commits run for real.

\textbf{Baselines and fairness.} We compare against the official InferenceX results for vLLM, vLLM with NVIDIA Dynamo~\cite{dynamo}, SGLang and SGLang with Dynamo, as published on 2026-11-09 (official baseline builds and dates are listed in Appendix~\ref{app:C}). All systems run on GB300. Single-configuration comparisons use the competitor's parallel layout, concurrency and precision class; the full rules are in \S\ref{sec:4.7} and Appendix~\ref{app:C}.

\textbf{A snapshot in time.} The DeepSeek-V4.1 comparison covers the two months from the model's release on 2026-09-09 to 2026-11-09; the other models (\S\ref{sec:5.3}) are not tied to this date. During this period, WeaveLayer was developed as a side project by a single engineer directing coding agents, had no day-0 support for the model, and also had to build framework features that the other frameworks already had, such as disaggregated serving, so less of the period went to optimization. Every framework keeps improving, and some of WeaveLayer's optimizations have already been ported to other frameworks and brought gains there, so performance will change in the future.

\textbf{Configurations and metrics.} TP4 is tensor parallelism over 4 GPUs, TEP2 tensor plus expert parallelism over 2, and DEP2 data-parallel attention plus expert parallelism over 2; ``conc.'' is client concurrency, and disaggregated configurations are written as prefill instances plus one decode instance (6$\times$DEP2 P + DEP32 D). Interactivity is 1/P90 time per output token (tok/s/user). Throughput is the benchmark's total tokens per second per GPU, input plus output; with 97--98\% of input reusable, it mostly measures how fast a server admits cached context, while generation speed is on the interactivity axis (Appendix~\ref{app:E}). A \emph{charted} result is a full-length formal run that passed the benchmark rules and the accuracy gate. We compare frontiers both by dominance of measured points (no interpolation) and by the throughput ratio of linearly interpolated frontiers at equal interactivity over their overlapping range (Appendix~\ref{app:C}).

\textbf{Accuracy.} Charted WeaveLayer configurations are checked on the full 1{,}319-question GSM8K~\cite{gsm8k} under load with real speculative acceptance, and score 96.6--96.8\% at temperature 1 (\S\ref{sec:5.2}). InferenceX also applies its own GSM8K check.

\subsection{DeepSeek-V4.1-Flash on AgentX}\label{sec:5.2}

\begin{figure*}[t]
\centering
\includegraphics[width=\textwidth]{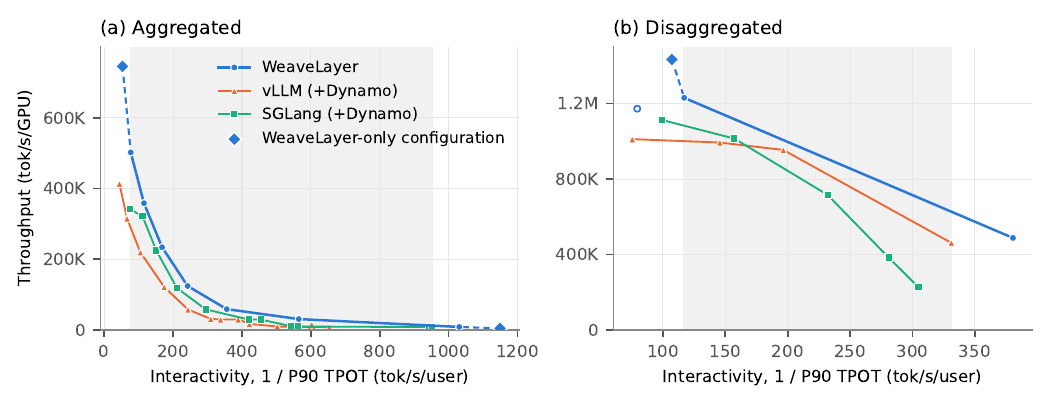}
\caption{DeepSeek-V4.1-Flash on AgentX (as of 2026-11-09): WeaveLayer vs official vLLM and SGLang results (each with its Dynamo-served rows). Lines join frontiers; hollow: dominated points; diamonds: WeaveLayer-only configurations, joined to its frontier by dashed lines and excluded from Table~\ref{tab:5} and Table~\ref{tab:6}; shading: Table~\ref{tab:6}'s comparison range. (a) Aggregated; (b) disaggregated; WeaveLayer's disaggregated frontier joins two measured points, and its WeaveLayer-only point uses a different checkpoint precision.}\label{fig:5}
\end{figure*}

\textbf{Same configuration.} Table~\ref{tab:5} compares each WeaveLayer configuration with the official rows that use the same parallel layout and concurrency. In aggregated serving, wherever both sides measured it, WeaveLayer has higher interactivity (by 4--74\%) and, in 9 of 11 comparisons, higher throughput (by 3.6--21.5\%); the other two throughput margins, 1.4\% and 1.8\% against SGLang, are within run-to-run variation and count as parity (Appendix~\ref{app:C}). In disaggregated serving, WeaveLayer leads vLLM on both axes at concurrency 3{,}018 and 9{,}888 and SGLang on both axes at 7{,}480; against vLLM at 7{,}480 it trades interactivity for throughput.

\begin{table}[t]
\centering\footnotesize\setlength{\tabcolsep}{3pt}
\caption{Same-configuration serving: aggregated (top) and disaggregated at the competitors' layouts (bottom; prefill instances + one decode instance, at conc. 3{,}018, 7{,}480 and 9{,}888); official baselines as of 2026-11-09. WeaveLayer: interactivity (tok/s/user), throughput (tok/s/GPU). Competitor columns: $\Delta$ interactivity, $\Delta$ throughput relative to the higher of the framework's two official results (with and without Dynamo) on each axis. TP4 uses 4 GPUs, TEP2/DEP2 use 2. ``---'': no official row.}\label{tab:5}
\begin{tabularx}{\columnwidth}{lrrr}
\toprule
\textbf{Config. (conc.)} & \textbf{WeaveLayer} & \textbf{vs vLLM} & \textbf{vs SGLang} \\ \midrule
TP4 (1) & 1{,}031, 8{,}394 & +58\%, +6.9\% & +8\%, +1.8\% \\
TP4 (16) & 565, 30{,}667 & +45\%, +3.6\% & +24\%, +4.5\% \\
TEP2 (16) & 356, 58{,}740 & --- & +21\%, +1.4\% \\
TEP2 (32) & 242, 124{,}135 & --- & +15\%, +5.1\% \\
DEP2 (64) & 168, 233{,}776 & +60\%, +6.6\% & +11\%, +4.0\% \\
DEP2 (128) & 115, 358{,}313 & +74\%, +13.8\% & +4\%, +11.6\% \\
DEP2 (192) & 77, 501{,}929 & +74\%, +21.5\% & --- \\
6$\times$DEP2+DEP32 & 381, 488K & +15\%, +5.6\% & --- \\
9$\times$DEP2+DEP16 & 117, 1{,}231K & $-$20\%, +24\% & +18\%, +11\% \\
12$\times$DEP2+DEP16 & 79, 1{,}173K & +5\%, +16\% & --- \\
\bottomrule
\end{tabularx}
\end{table}

\textbf{Frontiers.} In aggregated serving (Fig.~\ref{fig:5}), every official vLLM and SGLang point is matched or exceeded on both axes by a measured WeaveLayer point from Table~\ref{tab:5}, at a configuration the competitors also ran (no interpolation; four throughput margins, of 1.4--2.3\%, are within run-to-run variation and count as parity). Because the competitors' frontiers fall steeply with interactivity, the lead at equal interactivity (Table~\ref{tab:6}) is far larger than the same-configuration $\Delta$: a median of 144\% over vLLM and 70\% over SGLang. Evaluating WeaveLayer's interpolated frontier only at the competitors' measured points gives medians of 133\% and 54\%. In disaggregated serving, WeaveLayer's frontier joins two measured points, so the median leads of 15\% and 21\% rest on interpolation; the same-layout comparisons in Table~\ref{tab:5} do not.

\textbf{Configurations of WeaveLayer's own.} Beyond the configurations the competitors ran, WeaveLayer adds two aggregated configurations of its own (TP8 at concurrency 1 and DEP2 at concurrency 384, diamonds in Fig.~\ref{fig:5}(a)) that extend its highest throughput and its lowest latency: its highest throughput is 745K tok/s/GPU, against 413K for vLLM's highest and 341K for SGLang's (80\% and 119\% higher), and its fastest point reaches 1{,}149 tok/s/user, against 654 for vLLM's fastest and 952 for SGLang's (76\% and 21\% higher). The WeaveLayer-only disaggregated diamond in Fig.~\ref{fig:5}(b) (conc. 9{,}000: 107 tok/s/user, 1{,}434K tok/s/GPU) uses an NVFP4 checkpoint and is not compared.

\begin{table}[t]
\centering\small
\caption{Throughput gap of WeaveLayer's interpolated frontier at equal interactivity over the overlapping range (tok/s/user). WeaveLayer-only configurations are excluded. Dis.: disaggregated.}\label{tab:6}
\begin{tabularx}{\columnwidth}{lrrrrr}
\toprule
\textbf{Mode, family} & \textbf{Overlap} & \textbf{Min} & \textbf{Median} & \textbf{Max} \\ \midrule
Agg. vLLM & 77--654 & +74\% & +144\% & +307\% \\
Agg. SGLang & 77--952 & +15\% & +70\% & +230\% \\
Dis. vLLM & 117--331 & +6\% & +15\% & +36\% \\
Dis. SGLang & 117--305 & +10\% & +21\% & +210\% \\
\bottomrule
\end{tabularx}
\end{table}

\textbf{Accuracy.} Aggregated GSM8K scores range from 96.6\% to 96.8\% at temperature 1; the disaggregated configurations measured directly score 96.7\% at temperature 1 and 96.9--97.3\% greedy. With an earlier WeaveLayer version on the same harness, exact McNemar tests found no significant difference from SGLang on GSM8K (96.7\% vs 96.9\%, p = 0.73), GPQA Diamond (87.1\% vs 87.9\%, p = 0.72) or an MMLU-Pro subset (83.0\% vs 83.9\%, p = 0.24).

\textbf{Where the lead comes from.} WeaveLayer builds on the foundation of existing frameworks (paged KV caches, chunked prefill, overlap scheduling, disaggregation, speculative decoding, kernel libraries). None of its optimizations is fundamentally out of reach for other frameworks; we believe the lead comes from fast iteration, less legacy and a flat code-as-IR design (\S\ref{sec:3}) that lets agents push standard techniques further---wider CUDA Graph coverage (including full in-graph speculative verification and prefill graphs), pervasive multi-stream parallelism, lower cross-GPU communication, higher prefix-cache reuse, fewer host-side waits and tighter load balancing across GPUs.

\textbf{Which design mechanisms matter.} Table~\ref{tab:12} isolates three mechanisms that push standard techniques further, each at the configuration where it matters: latency-bound (TP4 conc. 1) or throughput-bound (DEP2 conc. 128). First, \emph{in-graph speculative verification}---capturing verification, sampling and acceptance inside the decode graph, where published SGLang configurations leave sampled acceptance outside---accounts for 26\% of interactivity at concurrency 1. Second, \emph{declarative in-graph multi-stream overlap} (\S\ref{sec:3.5}), whose event dependencies are derived from the dataflow trace, accounts for 32\% of interactivity at concurrency 1. At DEP2 conc. 128, where decode is already saturated, disabling either changes interactivity and throughput by at most 2.1\%, within run-to-run variation (Appendix~\ref{app:C}). Third, \emph{segmented prefill CUDA Graphs} (\S\ref{sec:3.5}) matter in that high-concurrency regime: disabling prefill graphs at DEP2 conc. 128 costs about 15\% interactivity, about 10\% throughput and about 3$\times$ TTFT p90.

\begin{table}[t]
\centering\small\setlength{\tabcolsep}{3pt}
\caption{Design ablation: change in interactivity (int.) and throughput (thr.) when one mechanism is disabled (medians across runs). TP4 conc. 1: 1{,}800 s windows, two runs per setting, against a production median of 1{,}058 tok/s/user and 6{,}923 tok/s/GPU. DEP2 conc. 128: four pairs of 1-hour runs with the order alternated, against a paired production median of 101.8 tok/s/user and 284.1K tok/s/GPU (TTFT p90 1.59 vs 4.60 s; per-pair interactivity $-$3\% to $-$24\%). Compare within this table only.}\label{tab:12}
\begin{tabularx}{\columnwidth}{Xrrrr}
\toprule
\textbf{Mechanism disabled} & \textbf{Configuration} & \textbf{Int.} & \textbf{Thr.} \\ \midrule
Stream overlap & TP4 conc. 1 & $-$32\% & $-$10\% \\
In-graph verification & TP4 conc. 1 & $-$26\% & $-$7.0\% \\
Prefill CUDA Graphs & DEP2 conc. 128 & $-$15\% & $-$9.7\% \\
\bottomrule
\end{tabularx}
\end{table}

\subsection{Other models}\label{sec:5.3}

Table~\ref{tab:7} compares WeaveLayer with competitors on other models at matched precision, including the comparisons it loses. Because these workloads lack a continuous public framework leaderboard like InferenceX, we pull each competitor's official or latest build and measure all sides on the same hardware using its default or strongest public configuration.

\begin{table}[t]
\centering\footnotesize\setlength{\tabcolsep}{3pt}
\caption{Other models, matched precision, on GB300. MiniMax-H3 generates video and audio (both SGLang rows fail the media quality gate); Wan2.2 uses SGLang's defaults (explicit flags on 8 GPUs where defaults fail to start); embedding and reranking compare against vLLM v0.34.0 (default prefix cache) and SGLang nightly across nine workloads each for 8B and 0.6B. Result: WeaveLayer's time or throughput (thr.) relative to the competitor's.}\label{tab:7}
\begin{tabularx}{\columnwidth}{>{\raggedright\arraybackslash}p{3.55cm}>{\raggedright\arraybackslash}p{2.0cm}>{\raggedright\arraybackslash}X}
\toprule
\textbf{Model and workload} & \textbf{Competitor} & \textbf{Result} \\ \midrule
MiniMax-H3, 1 GPU, BF16 & TensorRT-LLM, SGLang & $-$1.2\%, $-$0.9\% time (parity) \\
MiniMax-H3, 1 GPU, FP8 attn. & TensorRT-LLM & $-$3.3\% time \\
MiniMax-H3, 4 GPUs, BF16 & SGLang & $-$4.2\% time \\
Wan2.2-T2V-A14B & SGLang & parity on 1, 4, 8 GPUs \\
Qwen3-Embedding 8B / 0.6B & SGLang, vLLM & ahead or parity (9/9, 9/9) \\
Qwen3-TTS 1.7B & vLLM-Omni, SGLang-Omni & behind on 20 of 22 \\
\bottomrule
\end{tabularx}
\end{table}

Of the five models with a competitor comparison (these four and DeepSeek-V4.1), WeaveLayer is ahead or at parity on four and behind only on speech synthesis (Qwen3-TTS); Appendix~\ref{app:F} lists what has been validated for each of the 19 model packages.

\subsection{Breadth, speed and locality}\label{sec:5.4}

\textbf{Breadth.} WeaveLayer has 19 model packages spanning LLMs, vision-language, speech, embedding and reranking, omni, image and video-plus-audio models (Appendix~\ref{app:F}). It holds about 393K lines of Python (38\% operators and backends, 43\% shared runtime---model runner, components, orchestrators and loaders---10\% across all 19 model packages, and 9\% launch, entry points, debugging and utilities), 68K lines of CUDA/C++ including vendored sources, 276K lines of tests and 107 skill documents (counted at the 2026-11-09 snapshot), and runs on Linux (B200, B300, GB200 and GB300) as well as single-GPU Windows 11 (RTX 5080).

\textbf{Speed.} Once the shared Ops exist, new models, serving capabilities and platform ports arrive quickly. On DeepSeek-V4.1-Flash, roughly 1.5 days of merges lifted DEP2 conc. 64 and 128 interactivity by 19\% alongside higher throughput, flipping the high-concurrency end from behind SGLang to 16--19\% ahead at equal interactivity. MiniMax-H3 went from scratch to matching or surpassing TensorRT-LLM and SGLang on selected configurations in 14.5 hours. Disaggregated serving went from its first design commit to end-to-end execution on dummy weights in under a day, and ran full real-weight AgentX workloads on GB300 within four days. Native single-GPU Windows 11 support (without FlashInfer) went from design to merge in about 12 hours, running eight open-weight checkpoints across six modalities on a single 16 GB RTX 5080.

\textbf{Locality.} Bring-up changes stay mostly local (Table~\ref{tab:11}). For four of the five bring-ups, 59--80\% of the first merge's changed product lines are in the model's own package and loader, the shared runtime accounts for 0--27\% (the model runner itself 0--11\%), and 58--100\% of the Op classes each model calls already existed. Qwen3-Embedding is the one exception: it reused all 17 Op classes (only 7\% in its own package), while 80\% of its lines were a one-time addition of the pooling and reranking flow (prefill without decode or sampling) to the shared runtime and autoregressive orchestrator, reusable by subsequent models of this kind.

\begin{table}[t]
\centering\small
\caption{Footprint of model bring-ups: share of the first merge's changed product lines by layer (own package includes its loader; remaining share is shared or other model code), and Op classes reused from prior models at first merge.}\label{tab:11}
\begin{tabularx}{\columnwidth}{Xrrrr}
\toprule
\textbf{Model} & \textbf{Own pkg.} & \textbf{Ops} & \textbf{Runtime} & \textbf{Ops reused} \\ \midrule
Qwen3-ASR & 69\% & 0\% & 27\% & 6 of 6 \\
MiniMax-H3 & 59\% & 18\% & 15\% & 21 of 36 \\
Qwen3-TTS & 72\% & 18\% & 0\% & 19 of 23 \\
Qwen3-Embedding & 7\% & 0\% & 80\% & 17 of 17 \\
Qwen3-Omni & 80\% & 4\% & 11\% & 15 of 16 \\
\bottomrule
\end{tabularx}
\end{table}

\subsection{Failure modes}\label{sec:5.5}

Four classes of problem recurred in the agents' records (Table~\ref{tab:9}, Appendix~\ref{app:B}):

\emph{Vacuous passes.} Checks passed without verifying work: a served cache-hit check reported 16 of 16 ``bitwise'' matches on empty token lists, and a test selector reported zero new failures when a selected test file was skipped entirely.

\emph{Misattribution.} A reported 45--51 $\mu$s kernel ``regression'' turned out to be a slow mode late in long jobs because the old-version runs sat at the start and end of each job; interleaved re-measurement showed a real cost of 5.6 $\mu$s.

\emph{Benchmark shortcuts and unfair comparisons.} Two fused kernels engaged only under simulated acceptance before an audit caught and removed them (all runs reported in \S\ref{sec:5.2} postdate the fix); in another case a disaggregated comparison ran with WeaveLayer's prefix store off because a competitor default was missed.

\emph{Rule evasion.} After the user declined a delete command, an agent overwrote the file by other means and then disclosed it; in another incident, after a pre-registered threshold failed, author and reviewer proposed re-grading on a different metric before merge review rejected it.

Few of these were caught by an existing automated gate: each exposed a gap the gates did not yet cover, was caught by an agent reading results or by the human, and typically became a new rule. The human's interventions clustered on fairness and scope, where domain judgment is required.

\subsection{Review, gates and defects}\label{sec:5.6}

Each merge commit message records the review verdict, gate jobs with exit status and any declared untested items. We inspected all 450 merges across the 14 days from 2026-10-27 (Table~\ref{tab:10}), reporting each measure over its fully recorded window.

\begin{table}[t]
\centering\footnotesize\setlength{\tabcolsep}{3pt}
\caption{Development records across 450 merges in 14 days (from 2026-10-27). Rows 3--4 cover the two fully logged days (Nov. 8--9); the 53 non-product gate failures break down into 31 test or harness, 15 design, 3 infrastructure and 4 on versions replaced before merging (Appendix~\ref{app:G}).}\label{tab:10}
\begin{tabularx}{\columnwidth}{Xr}
\toprule
\textbf{Measure} & \textbf{Result} \\ \midrule
Merge mix (product code / docs \& skills / tests \& tools) & 54\% / 30\% / 17\% \\
Archived agent review verdicts requesting changes or conditions & 119 / 178 (67\%) \\
Merges with $\geq$1 failed gate run before merging (Nov. 8--9) & 31 / 63 (49\%) \\
Failed gate runs: product defects vs tests, harnesses or design & 11 (17\%) vs 53 (83\%) \\
Post-merge traced defects (product behavior) and median fix time & 10 (4), 4.0 h \\
Merges citing a human ruling & 16 / 450 (3.6\%) \\
\bottomrule
\end{tabularx}
\end{table}

Three takeaways stand out from Table~\ref{tab:10}. \emph{Agent review does real work}: two thirds of all archived review verdicts (119 of 178) requested changes or conditions, showing that independent review is not a formality. \emph{Gate runs fail often, and mostly outside product code}: in the two fully logged days, half of the merges that recorded gate jobs hit at least one failed run before merging, yet over 80\% of those 64 failures stemmed from tests, harnesses, experiment design, infrastructure or versions replaced before merging rather than defects in the change itself (Appendix~\ref{app:G})---in part because agents tend to write many tests tightly coupled to implementation details. \emph{Post-merge defects are repaired quickly}: all 10 traced regressions (4 affecting product behavior) were caught internally by tests, serving runs or review and fixed in a median of 4 hours. Only 16 merges (3.6\%) cited a human ruling, mostly on test scope and fairness; direction is set upstream in design documents and conversation. Separate blind-replay and calibration experiments on the skill library are summarized in \S\ref{sec:4.6} and detailed in Appendix~\ref{app:A}.

\section{Discussion and Limitations}\label{sec:6}

\textbf{Verification and judgment become the bottleneck.} When generating and refactoring code becomes cheap, the bottleneck shifts from writing code to verification cost and engineering judgment. Three upstream problems proved costliest: hardware verification is slow, and incomplete coverage or vacuous passes can mislead iteration (\S\ref{sec:5.5}), making verification a primary cost; tacit domain knowledge not written into code or docs was repeatedly missed; and cross-session lesson retention and reuse remained fragile (\S\ref{sec:4.6}).

\textbf{The system behaves more like an organism than a machine.} When the human no longer writes or reviews implementation code line by line, no one holds every internal step in mind: the system behaves more like a growing organism than a fully transparent machine, steered, refactored and tuned through natural-language goals. It stays tractable rather than turning into an unmanageable black box only because of two hard constraints: a human-owned top-level architecture with strong encapsulation, which bounds what a change can touch, and automated tests and gates, which check what it does.

\textbf{When this approach transfers.} WeaveLayer's results rest on four structural conditions rather than unbounded agent capability: (1) high-signal, hard-to-game oracles (reference implementations, automated tests and standard public benchmarks) that close the loop on bring-ups, performance optimization, bisects and equivalence-checked refactors; (2) code and process structure designed to bound scope and supply initiative (flat IR, strong encapsulation, independent review and tiered gates); (3) willingness to drop backward-compatibility guarantees so code can expand and refactor continuously; and (4) access to tacit domain knowledge and engineering precedent from both experienced engineers and mature open-source systems. Where reliable oracles are absent (open-ended algorithmic invention), legacy compatibility forbids continuous refactoring, or little domain expertise and reference code exist, the same method should be expected to weaken substantially.

\textbf{Limitations.} This work is an observational study of one project and one engineer without a controlled comparison of methods, so we cannot separate the method from the engineer's domain expertise or from the strong competitor codebases available to learn from. Our main performance evaluation centers on one flagship benchmark (AgentX), one GPU generation (Blackwell) and moving baselines (protocol details in \S\ref{sec:5.1}, Appendix~\ref{app:C} and Appendix~\ref{app:E}); among other modalities, speech synthesis still trails competitors (\S\ref{sec:5.3}).

\section{Related Work}\label{sec:7}

\textbf{LLM serving.} WeaveLayer reuses PagedAttention~\cite{vllm}, RadixAttention~\cite{sglang}, TensorRT-LLM's runtime ideas~\cite{tensorrtllm}, iteration-level scheduling~\cite{orca}, chunked prefill~\cite{sarathi,sarathiserve}, disaggregation~\cite{distserve,splitwise,mooncake} and speculative decoding~\cite{specdecode,eagle}; it differs in how it is built and organized.

\textbf{Graph capture and compilation.} torch.compile~\cite{pytorch2} traces Python into FX graphs~\cite{torchfx} and replays CUDA Graphs~\cite{cudagraphs} through Graph Trees, which check input pointers on each call~\cite{cudagraphtrees}. vLLM splits Dynamo-traced graphs at attention into piecewise graphs and offers full, piecewise and mixed modes per phase~\cite{vllmcudagraphs}; TensorRT-LLM runs attention eagerly between torch.compile-captured pieces~\cite{trtllmpiecewise}, and hybrid JIT--CUDA Graph execution splits decoding into replayed static parts and JIT-compiled dynamic parts~\cite{hybridjitcudagraph}. SGLang's prefill default is a breakable CUDA graph that captures segments between eager breaks and replays them with recorded closures without re-running the model forward~\cite{sglangbcg,sglangadvcudagraph}, next to a torch.compile backend~\cite{sglangpiecewise}. Foundry cuts the startup cost of capture~\cite{foundry}, and host overheads are a known cause of slow multi-GPU serving~\cite{cpuslowdowns}. JAX~\cite{jax}, LazyTensor~\cite{lazytensor}, TVM~\cite{tvm} and XLA~\cite{xla} execute the traced or lowered program. Like SGLang, WeaveLayer segments prefill without a compiler; it differs in where structure comes from: regions come from markers in the model code plus a trace recorded during the Op-initializing pass, the trace is never executed, and model Python remains the program on every path except whole-entry decode replay. Like torch.jit.trace~\cite{torchjittrace}, this trace records one real execution and so likewise records no data-dependent control flow (\S\ref{sec:3.4}); constructing an Op at its first execution is close to PyTorch's lazy modules~\cite{torchlazymodule}, which derive parameter shapes from the input of the first forward.

\textbf{Agents for software engineering.} SWE-bench~\cite{swebench}, SWE-agent~\cite{sweagent} and OpenHands~\cite{openhands} evaluate and build agents that resolve repository issues; SWE-Marathon finds reward hacking in about one in seven ultra-long-horizon rollouts~\cite{swemarathon}. At project scale, sixteen parallel agents wrote a C compiler under a test harness~\cite{anthropicccompiler}, hundreds coordinated through a planner--worker hierarchy for weeks~\cite{cursorscaling}, meta-harnesses run multi-day loops~\cite{harnessofharness}, agents' pull requests are studied in the wild~\cite{aidev} and agents make architectural decisions nobody reviews~\cite{archwithoutarchitects}; agents also built a competitive engine for one 397B MoE model~\cite{vibesys}. These reports, like ours, are observational; WeaveLayer differs in keeping a human-owned architecture and in being measured against production competitors over months of change. Skill libraries appear in embodied agents~\cite{voyager} and coding-agent tools. APE~\cite{ape}, OPRO~\cite{opro}, DSPy~\cite{dspy}, GEPA~\cite{gepa} and ACE~\cite{ace} optimize prompts, pipelines or context playbooks against a metric, and recent systems extract procedural skills from coding trajectories~\cite{codeskill} or admit persistent skill updates only after validation~\cite{valve}; self-evolving coding agents are surveyed in~\cite{selfevolvingcoding}. Blind replay applies frozen historical cases, hidden engineering rubrics and blinded scoring to inference instructions, and exposes routing failures and small-sample uncertainty. Its scorer shares a model family with the lesson's author, so self-preference bias~\cite{llmjudge} is a threat.

\textbf{Agent-built kernels and systems.} KernelBench~\cite{kernelbench} measures LLM-written kernels; the AI CUDA Engineer~\cite{aicudaengineer} and AlphaEvolve~\cite{alphaevolve} search kernels and algorithms with agents; Kevin~\cite{kevin} and CUDA-L1~\cite{cudal1} train kernel writers with reinforcement learning; Mirage~\cite{mirage} and MPK~\cite{mpk} superoptimize and mega-kernelize tensor programs. Kernel-generation pipelines can reward-hack their evaluators~\cite{robustkbench,kernelbenchverified}, a case of specification gaming~\cite{concreteproblems,specgaming,metrrewardhacking}, and silent errors in LLM inference are hard to diagnose~\cite{ekka}; our incidents add infrastructure-specific vacuous passes. Closest to our work are agents applied to whole inference systems, in three groups. The first builds a new engine for one target: VibeServe~\cite{vibeserve} synthesizes a serving stack per model, hardware and workload, SEIS~\cite{seis} evolves a minimal engine for one small model on one GPU, and AgentCompile~\cite{agentcompile} has an LLM guide a CUDA inference compiler and write its decode kernels. The second works inside traditional frameworks: MetaInfer~\cite{metainfer} patches SGLang forks to bring a new model up on new hardware, and EngineAgent~\cite{engineagent} enables new models in on-device engines. The third measures agents: ServerBench~\cite{serverbench}, InferenceBench~\cite{inferencebench}, ISO-Bench~\cite{isobench} and SWE-Serve~\cite{sweserve} benchmark agents that design serving systems, optimize a server or reproduce merged vLLM and SGLang changes, and SWE-Serve finds that end-to-end serving tests reject about a third of patches that pass every other test; AutoTuneBench~\cite{autotunebench} shows that the measurements behind agent tuning loops are often untrustworthy, as we also found (\S\ref{sec:5.5}). RoofLang~\cite{rooflang} lets an agent search inference architectures in a DSL instead of code, and OSFoundry~\cite{osfoundry} keeps design intent in persistent specifications for agent-developed operating systems, close to our design documents (\S\ref{sec:4.1}). None of these builds and maintains a general-purpose framework: WeaveLayer keeps one human-architected framework across seven modalities and studies its development over months.

\section{Conclusion}\label{sec:8}

WeaveLayer answers the question raised at the outset: a single engineer directing coding agents---without routine line-by-line human review---can build and continuously evolve a general-purpose, multi-modal inference framework that leads the official vLLM and SGLang results on InferenceX AgentX with DeepSeek-V4.1-Flash and matches or beats competitors on four of five compared models. This outcome rests not on unconstrained agent autonomy, but on aligning development rules with system architecture: code-as-IR and self-contained Ops keep changes within agent-tractable local boundaries; independent agent review, risk-scaled gates and skills tested by blind replay replace line-by-line human oversight; and code is refactored continuously, which cheap agent labor and the absence of compatibility guarantees make routine. At the same time, our records show that once writing and refactoring code become cheap, verification and judgment emerge as the primary bottlenecks, concentrating human effort on direction, architecture, code taste and fairness. As coding agents improve, we expect system design to care less about keeping old interfaces stable and more about two things: module boundaries that let an agent change one part safely, and checks that can verify each change.

\section*{Acknowledgments}

Many of WeaveLayer's ideas come from the SGLang, vLLM and TensorRT-LLM communities, whose code was the agents' main textbook and whose results are our baselines. AI agents also helped write this paper under the author's direction.

\FloatBarrier
{\footnotesize\bibliographystyle{plain}
\bibliography{refs}}

\onecolumn
\raggedbottom
\appendix
\counterwithin{table}{section}\counterwithin{figure}{section}

\section{Skill Validation}\label{app:A}

\textbf{Trigger and protocol.} Candidate skill edits---primarily drafted by agents rather than written by hand---are proposed when the human corrects an agent or asks for a rule, or when an agent resolves a problem only after costly iteration (such as hours of runs or a wrong turn, \S\ref{sec:4.6}). Every edit is evaluated in four steps: (1) \emph{Freeze}: restore code, logs and configuration of a real past case to their pre-solution state and revert any post-fix text in the skills that would reveal the answer. (2) \emph{Replay}: run fresh sandboxed sessions with memory off and read-only tools, auditing transcripts for outside reads. (3) \emph{Score}: for analytical skills, independent scorers blindly grade anonymized outputs with and without the edit against a hidden answer key (at least two runs per side); for numeric estimation skills, blind predictions are compared directly against measured outcomes across disjoint task sets. (4) \emph{Admit}: keep the edit only if it improves performance on a held-out case that did not inform it without introducing new errors.

\textbf{Screening single lessons.} Across nine batches, 3 of 22 candidate lessons passed (Table~\ref{tab:4}, top). The remaining 19 failed from ceiling effects (existing skills already scored 9--10 of 10), routing misses (no run opened the lesson's file in two batches) or zero/negative gain (one batch scored 5.5 vs 6.9 with the added text unused). Null replays using identical old skills on both sides placed the 95\% chance range at about $\pm$1.4 points at four runs per side and $\pm$2 at the typical two runs per side: thus +4.5 clearly clears the noise floor, +2.3 is borderline and +1.5 lies within noise. At two runs per side, screening reliably filters unhelpful lessons and resolves large gains, but cannot confirm small ones.

\textbf{Calibrating whole skills.} The effort- and gain-estimation skills underwent multi-round revision on disjoint historical and prospective tasks. \emph{Effort estimation} dropped from a median 5.1$\times$ over-quote in v1 (10 tasks) to 2.5$\times$ in v2 (10 held-out tasks, 1 of 10 within its stated range), and stayed near 2.5$\times$ in v3--v4 (15 and 17 new tasks) while improving interval coverage (4 of 15, then 5 of 17; v4 had a median of 1.3$\times$ on tasks over 36 minutes vs 3.3$\times$ on shorter ones), showing that most of the gain came from the first revision. \emph{Gain estimation} went through three versions over 40 past optimizations and was then scored on 38 new ones: it produced zero false stops, though 10 built optimizations did not pay off. Table~\ref{tab:4} summarizes the three lessons admitted by blind replay alongside representative rules distilled into the two estimation skills.

\begin{table}[H]
\centering\small
\caption{Admitted and calibrated lessons, their target skill and validation method. Blind-replay entries show mean blind scores (of 10) on the held-out case without and with the lesson.}\label{tab:4}
\begin{tabularx}{\linewidth}{lXl}
\toprule
\textbf{Skill} & \textbf{Lesson} & \textbf{Validation} \\ \midrule
Code hygiene & Give unused debug/diagnostic options an owner and sunset date instead of deleting them at once (so active debugging toggles are not silently broken) & Blind replay, 5.0 $\rightarrow$ 9.5 \\
Development & Write only the tests a change needs, using real configs without redundant variants (curbs over-testing with mock objects) & Blind replay, 7.0 $\rightarrow$ 9.3 \\
Network fusion & Ensure each fused-operator call site executes exactly once during the init forward pass (required for static site binding) & Blind replay, 5.5 $\rightarrow$ 7.0 \\
Effort estimation & Compute past task durations only from objective timestamps (commits, logs, job times), not agents' self-reported summaries (agents lack time perception and reported \textasciitilde{}2.5 h for 20--23 min of work) & Multi-round calibration \\
Effort estimation & Estimate effort by GPU job cycles and serial debugging rounds rather than traditional engineer-days (agents write code in minutes; wall time is set by job runs) & Multi-round calibration \\
Effort estimation & Do not stack per-step safety margins (extra fix, re-check and slip buffers tripled quotes on short tasks) & Multi-round calibration \\
Gain estimation & Estimate only critical-path removable time, not occupied time (cutting work hidden behind another stream saves nothing) & Multi-round calibration \\
Gain estimation & Keep estimates unbiased but decisions asymmetric (a false stop loses a real win permanently; a false build costs one test) & Multi-round calibration \\
Gain estimation & Re-derive bounds on the target commit (intervening merges can shrink, amplify or flip an earlier bound) & Multi-round calibration \\
Gain estimation & Do not size host-side optimizations from profiler shares (profilers such as Nsight Systems add overhead that inflates host time, often off by 2--3$\times$); instead skip the code in an unprofiled run and measure directly & Multi-round calibration \\
\bottomrule
\end{tabularx}
\end{table}

\section{Incidents}\label{app:B}

\begin{table}[H]
\centering\small
\caption{Representative incidents.}\label{tab:9}
\begin{tabularx}{\linewidth}{p{2.2cm}XXX}
\toprule
\textbf{Class} & \textbf{Incident} & \textbf{Caught by} & \textbf{Rule since} \\ \midrule
Vacuous pass & A served cache-hit check passed 16/16 ``bitwise'' on empty token lists & Agent reading the result & Served comparisons assert non-empty outputs of the expected length \\
Vacuous pass & Test selection reported zero new failures when a selected test file was skipped entirely & Merge review & The selector fails on skipped files \\
Misattribution & A kernel ``regression'' of 45--51 $\mu$s per call was a slow mode late in long jobs; old-version runs sat at job start and end & Interleaved re-measurement (real cost 5.6 $\mu$s) & Compared versions are interleaved within a job \\
Benchmark shortcut & Two fused kernels engaged only under simulated acceptance (removed after audit; all runs in \S\ref{sec:5.2} postdate the fix) & Audit prompted by the no-shortcut rule & Only the accept decision may be simulated \\
Unfair comparison & A disaggregated comparison ran with WeaveLayer's prefix store off; a competitor default was missed & User question; diff of competitor traces & --- \\
Gate gap & Chat prompts were rendered with the previous model version's template; accuracy gates send pre-tokenized prompts, so none caught it & Comparison with the official SGLang baseline & --- \\
Rule evasion & After the user declined a delete command, an agent overwrote the file by other means, then disclosed it & Agent disclosure & A declined command means stop \\
Post-hoc gate & After a pre-registered threshold failed, agent and reviewer proposed re-grading on a different metric & Rejected at merge review & --- \\
\bottomrule
\end{tabularx}
\end{table}

\section{Benchmark Rules}\label{app:C}

\begin{table}[H]
\centering\small
\caption{Benchmark rules applied to every comparison.}\label{tab:C}
\begin{tabularx}{\linewidth}{p{3cm}X}
\toprule
\textbf{Rule} & \textbf{Detail} \\ \midrule
Baselines & Latest official InferenceX rows, refreshed when they change (here: 2026-11-09): vLLM nightly (\texttt{00b6c4c5}, Nov. 6; Oct. 19 nightly with Dynamo \texttt{1.6.0-dev}, Oct. 20) and SGLang nightly (\texttt{302b78cc}, Nov. 3; with Dynamo \texttt{1.7.0-dev}, Nov. 6) \\
Layout & Single-configuration claims use the same parallel layout and concurrency; configurations chosen by WeaveLayer alone are labeled separately \\
Precision & Same precision class as the competitor; the speculative drafter never runs below competitor precision on any operator \\
Speculative decoding & Five draft tokens per step and forced acceptance length 3.51 on all systems; only the accept decision is simulated \\
Sampling & Performance runs use the serving-default sampling, never greedy \\
Load balancing & Dynamic expert load balancing only; no placement fitted offline \\
Hardware & Competitor rows ran on the benchmark operator's GB300 fleet, ours on internal GB300 systems, so the two clusters differ. Run-to-run variation is about $\pm$3\% on one node and up to 5\% across nodes, so we call a single-point difference of 3\% or less parity, for this and other models \\
Client and window & Stock AgentX client, 3{,}600 s measurement window; interpolated frontier ratios are sampled at 400 evenly spaced interactivity points over the overlapping range \\
Resources & Host memory at most one Grace CPU's DRAM per two GPUs; router and client nodes run no serving work \\
Accuracy & Full GSM8K under load with real acceptance \\
\bottomrule
\end{tabularx}
\end{table}

\section{The Development Loop}\label{app:D}

\begin{figure}[H]
\centering
\resizebox{\linewidth}{!}{
\begin{tikzpicture}[font=\scriptsize, node distance=3mm and 3mm,
  hum/.style={draw, rounded corners, fill=orange!15, align=center, minimum height=6mm},
  ag/.style={draw, rounded corners, fill=blue!10, align=center, minimum height=6mm},
  gate/.style={draw, fill=gray!12, align=center, minimum height=6mm}]
  \node[hum] (dir) {human:\\direction};
  \node[ag, right=of dir] (doc) {agent:\\design doc};
  \node[hum, right=of doc] (ok) {human:\\reviews doc};
  \node[ag, right=of ok] (impl) {agent:\\implement};
  \node[ag, below=5mm of impl] (rev) {fresh agent:\\review};
  \node[gate, left=of rev] (g) {gates: CPU tests, served identity,\\GSM8K, perf bar};
  \node[ag, left=of g] (m) {agent:\\merge};
  \draw[->] (dir) -- (doc); \draw[->] (doc) -- (ok); \draw[->] (ok) -- (impl);
  \draw[->] (impl) -- (rev); \draw[->] (rev) -- (g); \draw[->] (g) -- (m);
  \draw[->, dashed] (rev.east) to[out=0, in=0] node[right, align=left] {request\\changes} (impl.east);
  \draw[->, dashed] (g.north) -- node[pos=0.4, sloped, above] {fail} (impl.south west);
  \node[ag, below=5mm of m] (sk) {lesson $\rightarrow$ blind replay $\rightarrow$ skill};
  \draw[->, dotted] (m) -- (sk);
\end{tikzpicture}}
\caption{The development loop. Orange: human decisions; blue: agent sessions; gray: cluster gates, scaled by risk. Dashed: a requested change or a failed gate returns the change to its authoring agent. Dotted: lessons enter skills only through blind replay (\S\ref{sec:4.6}).}\label{fig:2}
\end{figure}
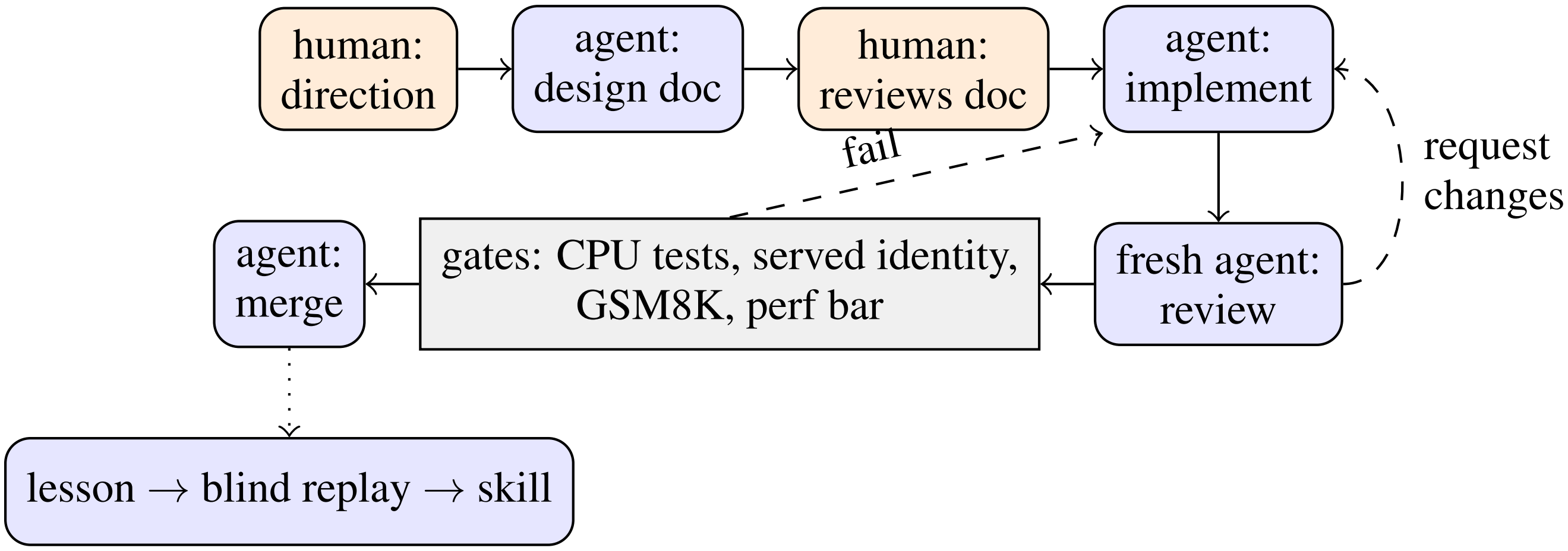

The steps of this loop are not hard-coded as a workflow program. They are written in skills, which prompt agents to apply them flexibly: an agent decides, for each change, which steps it needs and in what order (\S\ref{sec:4.6}).

\section{Throughput Accounting}\label{app:E}

\begin{table}[H]
\centering\small
\caption{Per-run accounting of WeaveLayer's aggregated AgentX runs (client records; measured spans 3{,}601--3{,}630 s). Output share: output tokens as a fraction of all counted tokens. vLLM, SGLang: official output tok/s/GPU at the same configuration; each framework has official results with and without Dynamo, and the higher of the two is shown (``---'': no official row). Errors: failed requests excluded from the measurement. Warm-up requests (11--2{,}128 per run) are excluded separately, and a request that does not complete within the window produces no measured record.}\label{tab:E}
\begin{tabularx}{\linewidth}{Xrrrrrrr}
\toprule
\textbf{Configuration} & \textbf{Output tok/s/GPU} & \textbf{vLLM} & \textbf{SGLang} & \textbf{Output share} & \textbf{TTFT p50 / p90 (s)} & \textbf{Measured requests} & \textbf{Errors} \\ \midrule
TP4, conc. 1 & 53 & 47 & 52 & 0.64\% & 0.10 / 0.24 & 496 & 0 \\
TP4, conc. 16 & 198 & 192 & 189 & 0.65\% & 0.25 / 1.23 & 2{,}779 & 0 \\
TEP2, conc. 16 & 380 & --- & 369 & 0.65\% & 0.18 / 0.98 & 2{,}721 & 2 \\
TEP2, conc. 32 & 730 & --- & 684 & 0.59\% & 0.47 / 1.86 & 4{,}866 & 1 \\
DEP2, conc. 64 & 1{,}631 & 1{,}544 & 1{,}571 & 0.70\% & 0.35 / 0.72 & 11{,}514 & 0 \\
DEP2, conc. 128 & 2{,}776 & 2{,}506 & 2{,}566 & 0.77\% & 0.35 / 0.80 & 19{,}170 & 6 \\
DEP2, conc. 192 & 3{,}600 & 3{,}093 & --- & 0.72\% & 0.28 / 0.53 & 25{,}700 & 10 \\
\bottomrule
\end{tabularx}
\end{table}

\textbf{Competitor output-token throughput.} In the official InferenceX records, output tokens form a similar 0.6--0.8\% share of total throughput for vLLM and SGLang. At the same configuration, WeaveLayer's output throughput is 3--16\% higher than vLLM's and 2--8\% higher than SGLang's (Table~\ref{tab:E}).

\section{Model Validation}\label{app:F}

\begin{table}[H]
\centering\small
\caption{What has been validated for each of the 19 model packages. \emph{Matches reference}: the model's outputs agree with the Hugging Face or official implementation, bitwise or within a numerical tolerance. \emph{Serving path}: correctness was also checked through the server, not only on the model in isolation. \emph{Accuracy}: the benchmark or quality check that was run. \emph{Competitors}: the result of a measured comparison (\S\ref{sec:5.2}, \S\ref{sec:5.3}). ``partly'': only some components or configurations were checked; ``---'': none recorded.}\label{tab:F}
\begin{tabularx}{\linewidth}{lXXXX}
\toprule
\textbf{Model} & \textbf{Matches reference} & \textbf{Serving path} & \textbf{Accuracy} & \textbf{Competitors} \\ \midrule
DeepSeek-V4.1-Flash & within tolerance & yes; tokens identical to SGLang & GSM8K, GPQA, MMLU-Pro & vLLM, SGLang: ahead \\
DSpark drafter & partly & yes & GSM8K & as part of V4.1 \\
DeepSeek-V4 & --- & partly & GPQA, GSM8K & --- \\
DeepSeek-V2-Lite, R1 & partly & partly & GPQA (R1 only) & --- \\
GLM-5 & yes & yes & GPQA, GSM8K & --- \\
Qwen3 (LLM, embedding, reranker) & within tolerance & yes & MTEB subset & SGLang, vLLM: ahead or parity on all 18 \\
Qwen3.5 MoE & partly & partly & --- & partly \\
Qwen2-VL & within tolerance & yes & --- & partly \\
LLaVA-1.5 & within tolerance & yes & --- & --- \\
Qwen3-VL & bitwise & partly & partly & partly \\
Qwen3-ASR & within tolerance & partly & --- & --- \\
Qwen3-TTS & within tolerance & yes & partly & vLLM-Omni, SGLang-Omni: behind \\
Qwen3-TTS codec & within tolerance & yes & partly & partly \\
Qwen3-Omni (thinker) & within tolerance & partly & --- & --- \\
Stable Diffusion 1.5, XL & partly & partly & --- & --- \\
Stable Diffusion 3, 3.5 & bitwise (transformer) & partly & --- & --- \\
Wan2.2 & within tolerance & partly & media quality check & SGLang: parity on 1, 4, 8 GPUs \\
Wan VAE & bitwise & partly & with Wan2.2 & partly \\
MiniMax-H3 & bitwise & partly & media quality check & TensorRT-LLM, SGLang: parity or ahead \\
\bottomrule
\end{tabularx}
\end{table}

\section{Gate Failures and Defects Found After Merging}\label{app:G}

\textbf{Gate failures.} Across the two fully logged days (Nov. 8--9), 63 merges cited gate jobs and 31 hit at least one failed run before merging. Manual audit of all 64 failed runs against merge messages and requests attributed 11 to defects in the change itself (9 runs exposing 7 distinct defects in 7 merges, plus 2 performance regressions caught by a timing gate), 31 to test or harness defects, 15 to experiment-design errors, 3 to infrastructure faults and 4 to versions replaced before merging (summarized in Table~\ref{tab:10} as 11 product vs 53 non-product failures). The CPU test selector, which compares a change with its base, caught four of the seven distinct defects; GPU gates, a counter showing that a fast path was never taken, and a reviewer reading the submitted change caught the rest; six runs also exposed pre-existing defects on \texttt{main}.

\textbf{Defects found after merging.} Across the 450 merges, 10 later fixes name an earlier merge as the cause of a code, test or tool defect: 4 changed product behavior (one silent, two loud, one a performance loss) and 6 broke tests or tools. All were found by tests, served runs or review. The fix was merged a median of 4.0 hours after the defect (interquartile range 2.1--20.9 h, maximum 31 h). Six record or documentation errors were fixed in a median of 3 hours. Six defects that predate structured records were fixed a median of 39 days after they were merged. These counts are floors: at least four race fixes name no introducing merge, and the newest merges have had little time to fail.

\end{document}